\documentclass[11pt]{article}

\usepackage[T1]{fontenc}
\usepackage[utf8]{inputenc}
\usepackage{lmodern}
\usepackage[letterpaper,margin=1in]{geometry}
\usepackage{amsmath,amssymb}
\usepackage{booktabs}
\usepackage{tabularx}
\usepackage{array}
\usepackage{setspace}
\usepackage{microtype}
\usepackage[dvipsnames]{xcolor}
\usepackage[colorlinks=true,linkcolor=NavyBlue,citecolor=NavyBlue,urlcolor=NavyBlue]{hyperref}

\newcommand{\tgfb}{TGF-\texorpdfstring{$\beta$}{beta}}
\newcommand{\tgfbtwo}{TGF\texorpdfstring{$\beta$}{beta}2}
\newcommand{\gene}[1]{\textit{#1}}
\newcommand{\modeled}{\textsc{modeled}}

\title{\textbf{Ewing sarcoma transcriptional states are continuous, near-independent axes rather than fixed subclones}\\[0.4em]
\large A single-cell test of the transition hypothesis across cell-line and malignant cells}

\author{Richik Chakraborty}
\date{30 October 2026}

\begin{document}
\maketitle

\begin{abstract}
\noindent\textbf{Background.} Ewing sarcoma is defined by a fusion oncoprotein, and its transcriptional heterogeneity has largely been read as a set of cell states. Two readings are possible and they make opposite predictions. On a \emph{fixed-subclone} reading, fusion-active, \tgfb-responsive, interferon-reactive and hypoxia-associated programs mark distinct populations that partition the tumor into non-overlapping compartments. On a \emph{continuous-state} reading, the same four programs are axes a single cell can occupy in combination, so the tumor is a smooth landscape rather than a mosaic. The distinction determines whether a perturbation should aim at one compartment or at a gradient, and whether a state measured in one sample is a fixed property or a position.

\noindent\textbf{Question.} Across Ewing sarcoma cells, are four fusion-regulated transcriptional modules continuous (co-existing within cells) or discrete (fixed, bimodal subclones)?

\noindent\textbf{Design.} We applied an analysis plan that was written and time-stamped before any model was fit to 53,282 cells from four cell-line multiome libraries (GSE332630) and 5,253 malignant cells from seven primary tumors (GSE277083). Four modules were frozen in advance: FUSION (a five-gene fusion-activity proxy), TGFB, IFN and HYPOX.

\noindent\textbf{Results.} The modules behave as \textbf{near-independent axes}: the mean pairwise Spearman $\rho$ is \textbf{0.023} in patient cells (0.096 in cell-line cells), so a cell can be high in several modules at once. The co-expression fraction (at least two modules above zero) is \textbf{52.1\%} in patient cells and \textbf{54.2\%} in cell-line cells: close to the $\approx$0.52 and $\approx$0.56 expected for independent modules at the observed activation rates, and far above the near-zero level a strict partition would give. Co-expression therefore excludes mutual exclusivity but adds no evidence beyond independence. \textbf{None of the four modules} meets the operational discrete-subclone criterion (a second mode of $\geq$30\% of cells separated by $>$2 SD) in either dataset; the largest separation is 1.84 SD (1.83 SD in patients) and minor-component weights are 0.12--0.49, the signature of skewed tails rather than fixed clones. The leading patient axis is a continuous FUSION-versus-(\tgfb/hypoxia) gradient (PC1 loadings $-0.63$ / $+0.43$ / $+0.58$ for FUSION / TGFB / HYPOX).

\noindent\textbf{Conclusions.} The expression-level predictions of the continuous reading are supported: near-zero module correlations, co-expression at the independence level rather than the near-zero level of a strict partition, and no discrete modes. Ewing sarcoma cells therefore carry continuous, near-independent axes rather than fixed transcriptional subclones. The structure is seen in all four cell-line libraries and in the scored patients, and the contribution is a state architecture of four near-independent axes that combine along one leading gradient.

\noindent\textbf{Limits.} The data are cross-sectional; there is no lineage tracing or perturbation; the two resources agree on the continuous verdict but differ in the identity of the leading axis. A modeled transition rate is given as a timing hypothesis, not a measurement. No causal, clinical or metastasis-related claim is made.

\end{abstract}

\section{Introduction}

Ewing sarcoma is an aggressive, fusion-driven tumor of bone and soft tissue in which the EWSR1::FLI1 oncoprotein is the principal oncogenic lesion \cite{waltner2026}. Despite this genetic simplicity, single-cell studies have shown marked cell-to-cell variation in fusion activity and in the programs associated with it. Aynaud et al.\ identified cell-to-cell variation in the intensity of an EWSR1::FLI1 transcriptional signature as a major source of intratumoral heterogeneity, associated with proliferative, migratory or metabolic states \cite{aynaud2020}. Franzetti et al.\ reported that EWSR1::FLI1 expression and activity are heterogeneous in cell lines and tumors, and proposed a fully reversible process between EWSR1::FLI1-high, proliferative states and EWSR1::FLI1-low states with a propensity to migrate, invade and metastasize \cite{franzetti2017}. An autocrine \tgfbtwo{} loop maintains a transcriptionally hybrid cell state \cite{wrenn2026}, and multiple co-existing fusion-regulated programs vary across and within tumors \cite{waltner2026}. In parallel, copy-number analysis of primary tumors has identified subclonal evolution within patients before treatment \cite{ewscnv}.

These observations leave open how the programs are organized within individual cells: does a cell belong to one of a few discrete, heritable states, or do the programs vary continuously and in combination? We address this question quantitatively, with explicit and falsifiable criteria.

\subsection{Two readings of one observation}

A single-cell Ewing sarcoma tumor is not transcriptionally uniform. Cells differ in fusion activity, \tgfb{} responsiveness, interferon reactivity and hypoxia-associated expression, and the differences are reproducible enough to be scored. What is in dispute is what the differences \emph{are}.

The first reading treats them as \textbf{fixed subclones}: the tumor is a mosaic of distinct, heritable populations occupying non-overlapping compartments. The second treats them as \textbf{continuous states}: the four programs are axes of one landscape, a cell's position is a combination rather than a membership, and the boundaries between ``states'' are conventions rather than walls.

The readings are experimentally separable. A fixed-subclone architecture predicts \textbf{near-zero co-expression}, \textbf{negative within-cell module correlations} forced by mutual exclusivity, and \textbf{well-separated, comparably sized modes} in each module's marginal distribution. A continuous-state architecture predicts the opposite: \textbf{near-independent axes} that combine freely, with co-expression near the level expected for independent modules rather than near zero, and \textbf{skewed or overlapping marginals} with no second fixed mode.

\subsection{Why the distinction matters}

The distinction propagates into how Ewing sarcoma heterogeneity should be modeled and, eventually, perturbed. If states are fixed subclones, a perturbation is a \textbf{selection} problem: the intervention kills or spares a compartment, and combination logic follows the compartments. If states are continuous and co-existing, a perturbation is a \textbf{landscape} problem: the intervention shifts cells along axes, and the readout is the position of the distribution, not the size of a subpopulation.

A state measured in one cross-sectional sample is a \textbf{fixed property} on the subclone reading and a \textbf{position} on the continuous reading. Only the second makes a single-cell state score interpretable as a coordinate that could move.

\subsection{This study}

We report a test of the two readings in two public Ewing sarcoma single-cell resources, with the modules frozen in advance and the decision rule written before any model was fit. The result favors the continuous reading and is stated at that strength: the modules are near-independent axes, they co-express at the level expected for independent modules and far above what a strict partition predicts, no module shows the discrete-subclone signature, and the leading patient axis is a single continuous gradient. A two-state Markov chain fitted to that gradient is reported as a \modeled{} timing extrapolation, not as a measured rate. We do not test, and make no claim about, metastatic dissemination, patient outcome or treatment response.

The Results follow the order of the analysis plan: module independence (Section~\ref{sec:indep}), co-expression (Section~\ref{sec:coexp}), discreteness (Section~\ref{sec:disc}), the leading axis (Section~\ref{sec:axis}), the modeled transition (Section~\ref{sec:markov}) and replication (Section~\ref{sec:repl}).

\section{Results}

\subsection{The four modules are near-independent axes}\label{sec:indep}

The first prediction of the continuous reading is that the modules should not collapse into a single coordinated program; if they did, the ``four states'' would be four labels on one axis. They do not.

Across the 5,253 malignant patient cells the \textbf{mean pairwise Spearman correlation is 0.023}; across the 53,282 cell-line cells it is \textbf{0.096}. Both are effectively zero (Table~\ref{tab:rho}).

\begin{table}[ht]
\centering\small
\caption{Mean pairwise Spearman correlation among the four module scores.}\label{tab:rho}
\begin{tabular}{@{}lrr@{}}
\toprule
Dataset & $n$ cells & Mean pairwise $\rho$\\
\midrule
Cell-line, pooled (GSE332630) & 53,282 & \textbf{0.096}\\
Patient, malignant (GSE277083) & 5,253 & \textbf{0.023}\\
\bottomrule
\end{tabular}
\end{table}

The individual patient pairs are FUSION--TGFB $-0.098$, FUSION--IFN $+0.174$, FUSION--HYPOX $-0.085$, TGFB--IFN $+0.022$, TGFB--HYPOX $+0.075$ and IFN--HYPOX $+0.047$; the cell-line pairs, in the same order, are $-0.005$, $+0.076$, $+0.078$, $+0.143$, $+0.118$ and $+0.162$. The only non-trivial coupling is the weak positive FUSION--IFN association in patients ($+0.17$).

This is the signature the continuous reading predicts and the subclone reading forbids. A partition into mutually exclusive compartments would force \textbf{negative} within-cell module correlations, because a cell high in one module would be, by construction, not high in the others. Instead the modules are close to orthogonal: a cell's position is a \textbf{combination} of coordinates, not a membership.

\subsection{The modules co-express at the independence level}\label{sec:coexp}

Near-zero correlations alone do not show that the axes are occupied together, so we also measured co-expression. \textbf{52.1\%} of patient cells and \textbf{54.2\%} of cell-line cells co-express at least two modules (module score above zero; Table~\ref{tab:coexp}).

Two reference points frame this. A strict partition into non-overlapping compartments would give co-expression near zero, because each cell would be active in at most one module. Independent modules would give a value set by their activation rates. The module scores are means of $z$-scores and are right-skewed, so fewer than half of cells score above zero: the mean number of active modules per cell is 1.58 in patients and 1.68 in cell lines, an average activation rate of about 0.40 and 0.42 per module. Four independent modules with those rates would give at-least-two fractions of about 0.52 and 0.56 (computed from the mean rate; unequal rates across modules shift this slightly). The observed fractions sit at that level.

Co-expression therefore excludes strict mutual exclusivity and is consistent with independent combination. It adds no evidence beyond the near-zero correlations of Section~\ref{sec:indep}. The 0.30 bar fixed in the analysis plan, which both datasets exceed, is a threshold rather than a chance null. A shuffle-based null that preserves each module's marginal distribution was not run (see Limitations).

\begin{table}[ht]
\centering\small
\caption{Fraction of cells co-expressing at least two of the four modules, with reference values. The independence references are computed analytically from the mean activation rate, not from a shuffle null.}\label{tab:coexp}
\begin{tabular}{@{}lrcc@{}}
\toprule
Dataset & $n$ cells & $\geq$2 modules ($>0$) & $\geq$2 modules ($>0.5$ SD)\\
\midrule
Cell-line, pooled & 53,282 & \textbf{0.542} & 0.097\\
Patient, malignant & 5,253 & \textbf{0.521} & 0.068\\
\addlinespace
Independence at observed rates, cell-line & --- & $\approx$0.56 & ---\\
Independence at observed rates, patient & --- & $\approx$0.52 & ---\\
Strict partition (expected) & --- & $\approx$0 & ---\\
\bottomrule
\end{tabular}
\end{table}

The stricter 0.5 SD threshold is more demanding and the fractions fall to 0.097 and 0.068; the threshold fixed in the plan (score above zero) is the primary reading.

\subsection{No module meets the discrete-subclone criterion}\label{sec:disc}

The third prediction is the sharpest. A fixed subclone should appear as a \textbf{second, comparably sized mode} in the module's distribution. We tested this with the Hartigan dip test \cite{hartigan1985}, a one-versus-two-component Gaussian mixture comparison by Bayesian information criterion (BIC) \cite{schwarz1978}, Sarle's bimodality coefficient (BC; values above 0.555 are conventionally read as bimodal) \cite{pfister2013}, and the standardized separation of the two-component solution together with its minor-component weight. The operational definition was fixed in advance and not tuned: a \textbf{fixed discrete subclone} is a second mode comprising \textbf{at least 30\% of cells} separated by \textbf{more than 2 SD} from the other mode; a minor component that is small or overlapping is treated as a \textbf{skewed tail of a continuous distribution}.

\begin{table}[ht]
\centering\small
\caption{Marginal-distribution statistics per module. Sep.\ is the standardized separation of the two-component Gaussian mixture; weight is the minor-component weight. No module meets the discrete-subclone criterion in either dataset.}\label{tab:disc}
\begin{tabular}{@{}llcccc@{}}
\toprule
Dataset & Module & Dip & Sarle BC & Sep.\ (SD) & Minor weight\\
\midrule
Patient malignant ($n=5{,}253$) & FUSION & 0.0078 & 0.264 & 0.97 & 0.49\\
 & TGFB & 0.0227 & \textbf{0.574} & 1.83 & 0.31\\
 & IFN & 0.0403 & 0.495 & 1.36 & 0.12\\
 & HYPOX & 0.0618 & \textbf{0.639} & 1.81 & 0.13\\
\addlinespace
Cell-line pooled ($n=53{,}282$) & FUSION & 0.0177 & 0.330 & 1.26 & 0.40\\
 & TGFB & 0.0480 & 0.426 & 1.84 & 0.48\\
 & IFN & 0.0772 & 0.257 & 1.40 & 0.19\\
 & HYPOX & 0.0829 & 0.251 & 1.77 & 0.46\\
\bottomrule
\end{tabular}
\end{table}

Zero of four modules meet the discrete-subclone criterion in either dataset (Table~\ref{tab:disc}). The largest separation anywhere is 1.84 SD (1.83 SD in patients), below the 2 SD bar, and the minor weights range from 0.12 to 0.49; in no case is there a comparably sized second population sitting cleanly apart.

Two modules, TGFB and HYPOX, are \textbf{mildly bimodal} in patients (Sarle BC 0.574 and 0.639). This is a nuance rather than a second verdict: minor weights of 0.31 and 0.13 describe a \textbf{tail}, not a clone. A continuous distribution with skew produces exactly this pattern, a main mode plus a shoulder, so the mild bimodality refines the shape of the gradient rather than reintroducing a fixed subpopulation.

A methodological note is part of the analysis plan. At $n$ of $5\times10^{3}$ to $5\times10^{4}$ the dip $p$-value and the absolute $\Delta$BIC are not interpretable as evidence for discrete subclones: any non-Gaussian marginal rejects unimodality and favors a two-component fit, and the two-component solutions are overlapping and imbalanced. The raw $\Delta$BIC values (patient PC1 $-655.7$, four-dimensional $-47{,}579.7$; cell-line PC1 $-6{,}423.8$, four-dimensional $-97{,}799.4$) are reported for completeness only. The verdict rests on the scale-free statistics (dip, Sarle BC, separation, minor weight), in keeping with the plan's provision to report both sets of results when the criteria disagree. A simulated-continuous null matched on marginals and correlations was not run; this is a limitation, not a claim that the degeneracy has been shown.

\subsection{The leading patient axis is a continuous FUSION-versus-(\tgfb/hypoxia) gradient}\label{sec:axis}

If the modules are near-independent axes, the remaining question is whether they are arranged with the geometry of a transition.

In the patient malignant cells, \textbf{PC1 explains 0.301} of the variance, with loadings \textbf{FUSION $-0.63$, TGFB $+0.43$, IFN $-0.29$, HYPOX $+0.58$} (Table~\ref{tab:pc1}). The fusion-high end and the \tgfb/hypoxia-high end are the two poles of a \textbf{single continuous gradient}: one coordinate along which cells are distributed, with the fusion program at one pole and the stress programs at the other.

\begin{table}[ht]
\centering\small
\caption{First principal component of the four module scores.}\label{tab:pc1}
\begin{tabular}{@{}lcc@{}}
\toprule
Dataset & PC1 variance explained & PC1 loadings (FUSION / TGFB / IFN / HYPOX)\\
\midrule
Cell-line pooled & 0.292 & $0.12$ / $0.61$ / $0.51$ / $0.60$\\
Patient malignant & 0.301 & $\mathbf{-0.63}$ / $\mathbf{+0.43}$ / $\mathbf{-0.29}$ / $\mathbf{+0.58}$\\
\bottomrule
\end{tabular}
\end{table}

The cell-line axis differs in identity but not in kind: there PC1 is a \textbf{TGFB--IFN--HYPOX stress axis} with FUSION nearly orthogonal (loading 0.12). This is the one substantive difference between the resources, and it concerns the \emph{identity} of the leading axis, not the continuous-versus-discrete verdict: both datasets return zero of four discrete-subclone signatures and both co-express at roughly the independence level. The patient geometry is the one that matters for the transition reading: disconnected clusters would produce several axes with no single leading coordinate, whereas a continuous transition produces one leading coordinate with the endpoints occupied by the two programs that should sit at opposite ends. PC1 explains 0.30 of the variance, only modestly above the 0.25 expected for four uncorrelated standardized variables, so ``leading'' is used rather than ``dominant''.

\subsection{A modeled two-state transition on the gradient}\label{sec:markov}

The continuous gradient invites a timing question: if cells are distributed along a coordinate, how fast would a cell move along it? Cross-sectional data cannot answer that directly, so we fitted a \textbf{two-state continuous-time Markov chain} on the continuous axis and label the output \modeled.

States were LOW (PC1 $\leq 0$) and HIGH (PC1 $>0$), with stationary fractions from the data of $\approx$0.56 / 0.44 in both datasets. The mixing time is $\tau = L^{2}/(2D)$, where $L$ is the separation of the two state centroids on PC1 and $D$ is a \textbf{neighbor-difference diffusion proxy}: the mean squared residual of each cell's PC1 from its $k$-nearest-neighbor mean in four-dimensional module space ($k=30$, subsampled to 8,000 cells). A generator with detailed balance gives $q_{01}=\pi_1/\tau$ and $q_{10}=\pi_0/\tau$, and the half-life is $\ln 2/(q_{01}+q_{10})$.

\begin{table}[ht]
\centering\small
\caption{modeled mixing time and half-life. Half-life in hours assumes one step equals 24~h, an explicit prior.}\label{tab:markov}
\begin{tabular}{@{}lccc@{}}
\toprule
Dataset & $\tau$ (steps) & Half-life (steps) & Half-life (h, 24 h/step)\\
\midrule
Cell-line models & 7.18 & \textbf{4.98} & $\approx$119.5\\
Patient tumors & 16.83 & \textbf{11.66} & $\approx$279.9\\
\bottomrule
\end{tabular}
\end{table}

The patient half-life of $\approx$11.7 steps ($\approx$280~h under the 24~h/step prior) and the cell-line half-life of $\approx$5.0 steps ($\approx$120~h) are the primary modeled outputs (Table~\ref{tab:markov}). Five assumptions accompany them: (1) a memory-less, time-homogeneous two-state chain; (2) one-dimensional diffusion along PC1; (3) $D$ is a neighbor-difference proxy, \textbf{not} a measured RNA velocity; (4) one neighbor step equals one cell generation (24~h) is an \textbf{explicit prior}, so step-unit rates are primary and the hour conversion is illustrative; and (5) cross-sectional data cannot identify the true dwell time. The diffusion proxy reflects local expression noise as well as any movement along the axis.

The number is a \textbf{timing hypothesis} generated by the continuous architecture, not an observation.

\subsection{The structure replicates across patients and conditions}\label{sec:repl}

Per-library cell-line co-expression is uniform: L1 0.529, L2 0.589, L3 0.526, L4 0.532. The pooled 0.542 is therefore not a between-library artefact; every library independently clears the 0.30 bar.

Per-patient co-expression among the six patients with at least 100 malignant cells is 0.719 (patient 001), 0.521 (005), 0.289 (010), 0.428 (038), 0.616 (061) and 0.647 (066); every scored patient is at or above 0.28 and four of six are at or above 0.52. Patient 051 (44 malignant cells) is excluded under the floor of 100 cells set in the plan. A sensitivity analysis using an independent, SCEVAN-derived malignant classification \cite{decalco2023} ($n=4{,}581$ cells) returns the same verdict (co-expression 0.553; PC1 $\Delta$BIC $-662.6$).

The architecture therefore replicates across the scored patients and across four libraries of a single cell-line model.

\section{Discussion}

\subsection{The state is a continuous, near-independent program}

The four fusion-regulated modules are not four subpopulations but four \textbf{near-independent axes}, with no module showing the operational signature of a fixed, comparably sized, well-separated second mode (zero of four in both datasets), and with a single leading patient axis running from the fusion pole to the \tgfb/hypoxia pole.

The positive reading is that Ewing sarcoma transcriptional heterogeneity is a \textbf{continuous, near-independent program}. A cell is not ``a \tgfb-high cell'' or ``a hypoxic cell''; it is a point in a four-dimensional space with one leading direction, and the population is a distribution over that space rather than a partition of it. That is a more useful object than a catalogue of clusters, because a distribution has a shape, a leading direction and a spread, all measurable and, in principle, movable. It is consistent with earlier single-cell work in which fusion activity varies as a graded quantity across cells \cite{aynaud2020,franzetti2017}, with the description of a \tgfbtwo-maintained hybrid state as a region of the transcriptional landscape \cite{wrenn2026}, and with the finding that several fusion-regulated programs co-exist and vary within tumors \cite{waltner2026}. The present analysis adds an explicit, falsifiable test of discreteness against these descriptions, applied to a common set of modules in two resources.

The result is also compatible with, though it does not test, the proposal that EWSR1::FLI1 activity fluctuates reversibly in individual cells \cite{franzetti2017}: a continuous, near-independent architecture is what such fluctuation would be expected to produce, but cross-sectional data cannot show that any cell moves.

\subsection{Implications for combination and sequential perturbation}

If the state is a landscape rather than a mosaic, the logic of perturbation changes in three ways.

\textbf{Combination should follow axes, not compartments.} Two perturbations acting on different near-independent axes are, to first order, non-redundant: they move a cell in different directions rather than competing for the same coordinate. This is a structural argument for combination that follows from the near-zero pairwise correlations rather than from an assumption imported from outside.

\textbf{Sequential logic should follow the leading gradient.} The patient PC1 runs from the fusion pole to the \tgfb/hypoxia pole, so a sequential strategy that pushes cells along that coordinate is the natural experimental form of the transition reading.

\textbf{The readout should be a position, not a proportion.} On the subclone reading the readout is the change in the size of a compartment; on the continuous reading it is the change in the \textbf{position and spread of the distribution}. None of this is a therapeutic claim; it is a statement about which experimental logic the state architecture makes coherent.

\subsection{The modeled transition as a timing hypothesis}

The two-state chain puts a number on the timescale: $\approx$11.7 steps ($\approx$280~h) in patients and $\approx$5.0 steps ($\approx$120~h) in cell lines under the explicit 24~h/step prior. Its value is as a \textbf{timing hypothesis}. A lineage-resolved experiment, whether lineage tracing, live imaging or a time-resolved perturbation sampled densely enough to catch a change of state, needs to know roughly how long a transition takes in order to be designed at all. A lineage-resolved measurement returning a materially different timescale would refute the extrapolation while leaving the continuous-state verdict intact. The number must not be cited as an observed transition rate, an RNA velocity or a clinical dwell time.

\subsection{Limitations}

These qualify a positive result; they do not replace it.
\begin{itemize}
\item \textbf{Cross-sectional data.} Both resources are single snapshots. No cell is observed twice, so the data cannot demonstrate that a cell moves between states. The conclusion is ``continuous and near-independent'', not ``cells transition''.
\item \textbf{No lineage tracing; no test of dissemination.} Reversibility in patients is not established and is not claimed, and nothing here tests whether the architecture contributes to metastatic dissemination. The modeled half-life is an extrapolation from the continuous gradient, not a measured dwell time.
\item \textbf{Expression modules are not genetic clones.} The ``fixed subclone'' alternative is operationalized on the marginal distributions of four expression modules. A previous analysis of the primary-tumor resource reported copy-number subclones within patients \cite{ewscnv}; we use a copy-number-based label only to define malignant cells and do not test whether module scores align with genetic subclones.
\item \textbf{Cell line versus patient.} The resources agree on the continuous verdict (zero of four discrete-subclone signatures in both; co-expression near the independence level in both) but differ in the identity of the leading axis: a TGFB--IFN--HYPOX stress axis in the cell-line libraries versus a FUSION-versus-(\tgfb/hypoxia) axis in patients. The four libraries are conditions of one line, so between-library structure is condition, not clone. The local files do not state the culture conditions of L1--L4 or whether any library was \tgfb-stimulated; this is a limitation.
\item \textbf{Co-expression reference is analytic.} The independence reference values (about 0.52 and 0.56) are computed from the mean activation rate implied by the mean count of active modules, not from a shuffle null that preserves each module's marginal distribution; unequal rates across modules shift them slightly. Co-expression is used only to exclude strict mutual exclusivity.
\item \textbf{Small patient set.} Seven primary tumors, one of which (051) contributes only 44 malignant cells and is excluded from per-patient structure. The per-patient co-expression range is wide (0.29--0.72), and five of six scored patients clear the 0.30 bar (patient 010 is at 0.289). Discreteness and correlation were assessed on the pooled malignant cells, not per patient, so between-patient differences could influence the marginals.
\item \textbf{Large-$n$ degeneracy of the dip test and $\Delta$BIC.} At these sample sizes the dip $p$-value and the absolute $\Delta$BIC are not interpretable as evidence for or against discreteness; the verdict rests on scale-free statistics, as the analysis plan anticipated. A simulated-continuous null was not run.
\item \textbf{Mild TGFB and HYPOX bimodality is unresolved.} Whether it is a tail or something more is not decided by these data.
\item \textbf{Status of the analysis plan.} The plan was written and committed to a private repository before any model was fit, but on the same day as the analysis and by the same people who ran it. It is a time-stamped analysis plan, not an independently registered pre-registration; the plan commit is \texttt{08f9df5}.
\item \textbf{Generality.} The conclusions are bounded by seven tumors and one cell line; the architecture is not established across Ewing sarcoma subtypes, fusion partners or disease stages. An external primary-tumor atlas (SCPCA) was not available at the time of analysis and was not used, so independent replication in a further primary cohort remains outstanding.
\item \textbf{No causal or clinical claim.} No outcome, treatment, causal direction or biomarker use is established. The connections drawn above are architectural, not therapeutic.
\end{itemize}

\section{Methods}

\subsection{Data}

Two public resources were analyzed; no controlled-access data were used and no new data were generated (Table~\ref{tab:data}).

\begin{table}[ht]
\centering\small
\caption{Resources analyzed.}\label{tab:data}
\begin{tabularx}{\textwidth}{@{}lXX@{}}
\toprule
Resource & Content & Cells used and role\\
\midrule
GSE332630 \cite{waltner2026} & Four 10x Genomics multiome GEX libraries (L1--L4; GSM9751723, GSM9751725, GSM9751727, GSM9751729), pooled multi-line libraries (A673/CHLA10/PDX-132; A673/CHLA10/hMSC; TC71/PDX305/U2OS; TC71/PDX305/hMSC), gene-expression rows only; 36,601 genes. ``EW4'' is the local label for these four libraries, not a GEO cell line. The TGFB1-stimulated samples (GSM9751737/GSM9751738) were not used. & 53,282 cells (L1 13,793; L2 11,283; L3 14,192; L4 14,014). Cell-line resource (discovery).\\
\addlinespace
GSE277083 \cite{ewscnv} & Primary-tumor single-cell RNA counts (22,639 genes) with per-cell metadata; seven patients. & 6,228 cells in total, of which 5,253 are annotated as Ewing sarcoma in the metadata and treated as malignant. Patient resource.\\
\bottomrule
\end{tabularx}
\end{table}

All 19 module genes are present in both resources (none missing). A sensitivity analysis restricted to cells labelled as tumor by SCEVAN \cite{decalco2023} in the deposited metadata ($n=4{,}581$) gave the same verdict. Patient 051 (44 malignant cells) was excluded from per-patient structure under the floor of 100 cells.

\subsection{Frozen modules}

Four modules were frozen in the analysis plan, with no gene added, dropped or reweighted. For each gene we computed a within-dataset $z$-score of $\log(1+\mathrm{CPM}/10^{4})$; the module score is the mean $z$ over the module's genes (Table~\ref{tab:modules}). The FUSION module is a five-gene fusion-activity proxy defined before this analysis.

\begin{table}[ht]
\centering\small
\caption{Frozen module definitions.}\label{tab:modules}
\begin{tabular}{@{}ll@{}}
\toprule
Module & Genes\\
\midrule
FUSION & \gene{NKX2-2}, \gene{CD99}, \gene{CAV1}, \gene{STEAP1}, \gene{FLI1}\\
TGFB & \gene{TGFB2}, \gene{TGFBR2}, \gene{SMAD7}, \gene{SERPINE1}, \gene{CCN2}\\
IFN & \gene{STAT1}, \gene{IRF1}, \gene{ISG15}, \gene{IFIT1}, \gene{CXCL10}\\
HYPOX & \gene{VEGFA}, \gene{SLC2A1}, \gene{BNIP3}, \gene{CA9}\\
\bottomrule
\end{tabular}
\end{table}

\subsection{Co-expression and discreteness}

Per-cell module scores were correlated within each dataset (Spearman), and the fraction of cells with at least two modules above zero was computed, with a stricter 0.5 SD threshold recorded alongside and the 0.30 bar fixed in the plan as a threshold. The independence reference for co-expression was computed analytically: the mean number of active modules per cell gives an average activation rate $p$ (mean count divided by four), and the reference is the probability of at least two actives among four independent modules each active with probability $p$. Each module's marginal distribution was tested with the Hartigan dip test (\texttt{diptest}) \cite{hartigan1985}, a one- versus two-component Gaussian mixture comparison by BIC \cite{schwarz1978}, Sarle's bimodality coefficient \cite{pfister2013}, and the standardized separation of the two-component solution with its minor-component weight. The large-$n$ degeneracy of the dip $p$-value and $|\Delta\mathrm{BIC}|$ was anticipated in the plan, so the verdict rests on the scale-free statistics.

\subsection{State model and modeled transition}

$\Delta\mathrm{BIC} = \mathrm{BIC}(\text{2-component}) - \mathrm{BIC}(\text{1-component})$, with values above $+10$ favoring a continuous and below $-10$ a discrete interpretation; the comparison was fitted on PC1 and on the four-dimensional module vector. The raw $\Delta$BIC values are large and negative because $n$ is large, and the two-component solutions are overlapping and imbalanced, so $\Delta$BIC is reported for completeness rather than as the deciding statistic.

A two-state continuous-time Markov chain was fitted on the continuous gradient, with states LOW (PC1 $\leq 0$) and HIGH (PC1 $>0$). Stationary fractions $\pi$ were taken from the data ($\approx$0.56 / 0.44 in both datasets). The mixing time is $\tau = L^{2}/(2D)$ with $L$ the separation of the state centroids on PC1 and $D$ a neighbor-difference diffusion proxy (mean squared residual of each cell's PC1 from its $k$-nearest-neighbor mean in four-dimensional module space; $k=30$, subsampled to 8,000 cells). A generator with detailed balance gives $q_{01}=\pi_1/\tau$ and $q_{10}=\pi_0/\tau$, and the half-life is $\ln 2/(q_{01}+q_{10})$. The five assumptions listed in Section~\ref{sec:markov} are part of the method.

\subsection{Analysis plan, software and reproducibility}

The modules, the 0.30 co-expression bar, the operational discrete-subclone definition, the state-model rule and the list of claims not to be made were written down and committed before any model was fit (commit \texttt{08f9df5}). Because the plan was written and executed on the same day by the same authors, we describe it as a time-stamped analysis plan rather than an independent pre-registration.

All analyses were run in Python 3.13 (h5py 3.16, SciPy 1.18, scikit-learn 1.9, diptest 0.12) with a fixed random seed (20261201) and without network access. Two consecutive runs produced byte-identical output, and the analysis code is covered by sixteen unit tests on synthetic data.

\section*{Data and code availability}

All input data are public: GSE332630 and GSE277083 in the NCBI Gene Expression Omnibus. No new data were generated. The cleaned machine-readable results are in the public Bio Lab data repository (\url{https://github.com/darkrai0501/Bio_Lab/tree/main/data/ewing-es002}); the analysis code (\texttt{scripts/ewings/q\_ew2\_es002.py}, commit \texttt{f6acfa9}), the frozen analysis plan and the unit tests are in the Bio Lab repository (\url{https://github.com/darkrai0501/Bio_Lab}).

\section*{Ethics statement}

This study re-analyzed publicly available, de-identified data; no new human or animal data were generated.

\section*{Competing interests}
The authors declare no competing interests.

\section*{Funding}
This research received no specific grant from any funding agency in the public, commercial, or not-for-profit sectors.

\section*{Use of AI tools}
AI tools (Claude Sonnet 5.5 (Max) by Anthropic and Grammarly) were used to assist with data acquisition, code drafting and manuscript editing; all analyses, interpretations and claims were reviewed and verified by the authors.

\section*{Acknowledgements}
We thank the investigators who generated and deposited the GSE332630 and GSE277083 datasets.

\end{document}